\ifdefined\ASEreview
  \documentclass[10pt,conference]{IEEEtran}
  \usepackage[T1]{fontenc}
  \usepackage{cite}
\else
  \documentclass[sigconf,nonacm,authorversion]{acmart}
\fi

\usepackage{booktabs}
\usepackage{multirow}
\usepackage{graphicx}
\usepackage{amsmath}
\usepackage{xcolor}
\usepackage{hyperref}
\usepackage{balance}
\usepackage{microtype}
\ifdefined\ASEreview
  \hypersetup{hidelinks,pdfauthor={Anonymous},pdftitle={Scoping Runbook Retrieval for LLM-Based Microservice Diagnosis}}
  \newcommand{\Description}[1]{}
\fi
\newcommand{\finding}[1]{\par\noindent\textbf{#1.}\enspace}

\newcommand{\TotalLiveEps}{820}
\newcommand{\TotalCases}{40}
\newcommand{\KClusters}{40}
\newcommand{\UnseenCases}{17}
\newcommand{\VFourTwoTwoEps}{320}

\newcommand{\ArmZeroEntPct}{57.5\%}

\newcommand{\ArmBEmPct}{12.5\%}

\newcommand{\ArmEEntPct}{65.0\%}

\newcommand{\ArmFEntPct}{60.0\%}
\newcommand{\ArmFEmPct}{22.5\%}
\newcommand{\ArmHLeakPct}{90.0\%}

\newcommand{\ArmFClopperUB}{7.22\%}
\newcommand{\HFourTurnOneRatio}{12.99$\times$}
\newcommand{\HFourTotalRatio}{2.79$\times$}
\newcommand{\HFourCostRatio}{2.13$\times$}
\newcommand{\ScaleSixTurnOneRatio}{30.32$\times$}
\newcommand{\ScaleSixTotalRatio}{4.62$\times$}
\newcommand{\ScaleSixCostRatio}{3.09$\times$}
\newcommand{\DSOnArmFEnt}{60.0\%}
\newcommand{\DSOnArmFEm}{45.0\%}
\newcommand{\DSOnArmBEm}{35.0\%}
\newcommand{\DSOnArmHEm}{35.0\%}
\newcommand{\DSOnArmZeroEm}{37.5\%}

\newcommand{\DSOnArmHLeak}{97.5\%}

\newcommand{\DSOnTotalX}{1.35$\times$}

\newcommand{\DSOnPullPct}{79.2\%}
\newcommand{\DSOnPullTurn}{19.5}
\newcommand{\DSOffArmFEnt}{47.5\%}
\newcommand{\DSOffArmFEm}{37.5\%}
\newcommand{\DSOffArmBEnt}{45.0\%}
\newcommand{\DSOffArmHEnt}{55.0\%}
\newcommand{\DSOffArmZeroEnt}{60.0\%}

\newcommand{\DSOffArmHLeak}{80.0\%}

\newcommand{\DSOffTotalX}{1.98$\times$}

\newcommand{\DSOffPullPct}{31.2\%}
\newcommand{\DSOffPullTurn}{9.0}

\newcommand{\GlmTurnOneRatio}{11.83$\times$}
\newcommand{\GlmTotalRatio}{1.93$\times$}
\newcommand{\ArmFMedPullTurn}{14.0}
\newcommand{\ArmFMedPullRatio}{90.5\%}

\newcommand{\TableMainConfirmatory}{%
\begin{table*}[t]
\centering
\caption{Gemini on 40 incidents with 240 runbooks. Parentheses give hits. Unseen reports Entity EM on 17 cases. Foreign measures episodes with an out-of-workspace return. Dashes denote no retrieval interface. Input counts are medians in tokens. Cost sums all 40 episodes.}
\label{tab:main-confirmatory}
\footnotesize\renewcommand{\arraystretch}{1.14}\setlength{\tabcolsep}{1.5pt}
\begin{tabular*}{\textwidth}{@{\extracolsep{\fill}}lrrrrrrr@{}}
\toprule
\textbf{Arm / policy} & \textbf{Entity EM} & \textbf{Exact EM} & \textbf{Unseen} & \textbf{Foreign} & \textbf{First input} & \textbf{Total input} & \textbf{Cost} \\
\midrule
0 / NoKB & 57.5\% (23) & 12.5\% (5) & 64.7\% & -- & 4,867 & 603,244 & \$2.90 \\
B / Packed & 55.0\% (22) & 12.5\% (5) & 52.9\% & -- & 65,956 & 1,113,149 & \$3.46 \\
\addlinespace[3pt]
C / Push-FH & 60.0\% (24) & 17.5\% (7) & 52.9\% & 65.0\% & 5,335 & 444,447 & \$1.91 \\
E / Push-OG & 65.0\% (26) & 22.5\% (9) & 70.6\% & 0.0\% & 5,333 & 455,625 & \$1.99 \\
\addlinespace[3pt]
H / Pull-FH & 50.0\% (20) & 20.0\% (8) & 52.9\% & 90.0\% & 5,076 & 400,267 & \$1.71 \\
F / Pull-OG & 60.0\% (24) & 22.5\% (9) & 70.6\% & 0.0\% & 5,076 & 399,036 & \$1.73 \\
\bottomrule
\end{tabular*}
\end{table*}
}

\newcommand{\TablePrimaryHypotheses}{%
\begin{table*}[t]
\centering
\caption{Primary Gemini contrasts on 40 paired incidents. Effects are first minus second in percentage points (pp) or the ratio of medians (H4). Intervals are paired bootstrap intervals for H1 and H2. The one-sided H3 bound applies to F alone.}
\label{tab:primary-hypotheses}
\footnotesize\renewcommand{\arraystretch}{1.14}\setlength{\tabcolsep}{1.5pt}
\begin{tabular*}{\textwidth}{@{\extracolsep{\fill}}lllllrr@{}}
\toprule
\textbf{ID} & \textbf{Comparison} & \textbf{Endpoint} & \textbf{Effect} & \textbf{95\% interval or bound} & \textbf{Raw $p$} & \textbf{Holm $p$} \\
\midrule
H1 & F vs. 0 & Entity EM & +2.5 pp & [-15.0, +17.5] pp & 1.0000 & 1.0000 \\
H2 & F vs. E & Entity EM & -5.0 pp & [-20.0, +10.0] pp & 0.7539 & 1.0000 \\
H3 & H vs. F & Foreign return & +90.0 pp & F upper bound \ArmFClopperUB & $<0.001$ & $<0.001$ \\
H4 & B vs. F & Total input & \HFourTotalRatio & --- & $<0.001$ & $<0.001$ \\
\bottomrule
\end{tabular*}
\end{table*}
}

\newcommand{\TableDeepSeekThinking}{%
\begin{table*}[t]
\centering
\caption{DeepSeek on the same 40 incidents in each mode. Unseen gives Entity EM and Exact EM on 17 cases. Total input is the median prompt token count. Cost is the sum in USD equivalents and time is the mean in seconds.}
\label{tab:deepseek-thinking}
\footnotesize\renewcommand{\arraystretch}{1.14}\setlength{\tabcolsep}{1.5pt}
\begin{tabular*}{\textwidth}{@{\extracolsep{\fill}}llrrrrrrr@{}}
\toprule
\textbf{Mode} & \textbf{Arm / policy} & \textbf{Entity EM} & \textbf{Exact EM} & \textbf{Unseen (E / X)} & \textbf{Foreign} & \textbf{Total input} & \textbf{Cost} & \textbf{Time} \\
\midrule
OFF & 0 / NoKB & 60.0\% (24) & 42.5\% (17) & 82.3\% / 47.1\% & -- & 2,793,570 & \$1.76 & 108.6 \\
 & B / Packed & 45.0\% (18) & 35.0\% (14) & 64.7\% / 47.1\% & -- & 5,041,050 & \$2.44 & 103.1 \\
 & H / Pull-FH & 55.0\% (22) & 37.5\% (15) & 82.3\% / 47.1\% & 80.0\% & 3,390,294 & \$2.01 & 118.3 \\
 & F / Pull-OG & 47.5\% (19) & 37.5\% (15) & 58.8\% / 47.1\% & 0.0\% & 2,551,582 & \$1.52 & 102.7 \\
\midrule
ON & 0 / NoKB & 57.5\% (23) & 37.5\% (15) & 82.3\% / 52.9\% & -- & 2,220,700 & \$2.00 & 195.3 \\
 & B / Packed & 60.0\% (24) & 35.0\% (14) & 76.5\% / 41.2\% & -- & 3,624,828 & \$2.65 & 180.8 \\
 & H / Pull-FH & 57.5\% (23) & 35.0\% (14) & 76.5\% / 35.3\% & 97.5\% & 2,124,229 & \$1.84 & 177.6 \\
 & F / Pull-OG & 60.0\% (24) & 45.0\% (18) & 100.0\% / 64.7\% & 0.0\% & 2,684,358 & \$2.04 & 169.6 \\
\bottomrule
\end{tabular*}
\end{table*}
}

\newcommand{\TableScaleCurve}{%
\begin{table*}[t]
\centering
\caption{Gemini scaling study. The same 20 incidents contribute to each row, including the subset at 240 runbooks. Input columns report median tokens per episode. Cost sums all 20 episodes.}
\label{tab:scale-curve}
\footnotesize\renewcommand{\arraystretch}{1.14}\setlength{\tabcolsep}{1.5pt}
\begin{tabular*}{\textwidth}{@{\extracolsep{\fill}}llrrrrr@{}}
\toprule
\textbf{Runbooks} & \textbf{Policy} & \textbf{Entity EM} & \textbf{Exact EM} & \textbf{First input} & \textbf{Total input} & \textbf{Cost} \\
\midrule
60 & Packed & 55.0\% (11) & 25.0\% (5) & 19,374 & 522,988 & \$1.00 \\
 & Pull-OG & 50.0\% (10) & 35.0\% (7) & 5,076 & 276,817 & \$0.80 \\
\addlinespace[3pt]
240 & Packed & 65.0\% (13) & 20.0\% (4) & 65,956 & 1,126,869 & \$1.81 \\
 & Pull-OG & 60.0\% (12) & 30.0\% (6) & 5,076 & 424,530 & \$0.86 \\
\addlinespace[3pt]
600 & Packed & 60.0\% (12) & 20.0\% (4) & 153,887 & 2,240,595 & \$2.86 \\
 & Pull-OG & 65.0\% (13) & 10.0\% (2) & 5,076 & 484,807 & \$0.92 \\
\bottomrule
\end{tabular*}
\end{table*}
}

\newcommand{\TableCrossModelGLM}{%
\begin{table}[t]
\centering
\caption{GLM with optional retrieval. Counts are out of 24 incidents. Input is the mean cumulative prompt size in thousands of tokens.}
\label{tab:glm-crossmodel}
\footnotesize\renewcommand{\arraystretch}{1.14}\setlength{\tabcolsep}{1.5pt}
\begin{tabular*}{\columnwidth}{@{\extracolsep{\fill}}lrrrr@{}}
\toprule
\textbf{Arm / policy} & \textbf{Entity} & \textbf{Exact} & \textbf{Foreign} & \textbf{Input (k)} \\
\midrule
0 / NoKB & 12 & 6 & -- & 848.3 \\
B / Packed & 12 & 7 & -- & 1,880.5 \\
C / Push-FH & 13 & 8 & 9 & 780.3 \\
H / Pull-FH & 13 & 6 & 9 & 1,121.4 \\
F / Pull-OG & 11 & 5 & 0 & 973.3 \\
\bottomrule
\end{tabular*}
\end{table}
}

\newcommand{\TableOfflineAblation}{%
\begin{table}[t]
\centering
\caption{Offline replay of 94 Gemini queries. Foreign measures returned slots. Hits and reciprocal ranks refer to the gold entity.}
\label{tab:offline-ablation}
\footnotesize\renewcommand{\arraystretch}{1.14}\setlength{\tabcolsep}{1.5pt}
\begin{tabular*}{\columnwidth}{@{\extracolsep{\fill}}lrrrr@{}}
\toprule
\textbf{Ranking} & \textbf{Foreign} & \textbf{Hit@1} & \textbf{Hit@4} & \textbf{MRR} \\
\midrule
Global hybrid & 50.00\% & 38.30\% & 59.57\% & 0.4699 \\
Scoped hybrid & 0.00\% & 53.19\% & 74.47\% & 0.6321 \\
Scoped object & 0.00\% & 62.77\% & 63.83\% & 0.6303 \\
\bottomrule
\end{tabular*}
\end{table}
}

\begin{document}

\ifdefined\ASEreview
\title{Scoping Runbook Retrieval for\\LLM-Based Microservice Diagnosis}
\else
\title[Scoping Runbook Retrieval for LLM-Based Microservice Diagnosis]{Scoping Runbook Retrieval for\texorpdfstring{\\}{ }LLM-Based Microservice Diagnosis}
\fi
\ifdefined\ASEreview
\author{\IEEEauthorblockN{Anonymous Authors}}
\else

\hypersetup{pdfauthor={Chao Li, Jia Chen, Xiaomin Zhang, Le Chen, Daiyuan Yu, Yihong Wu, Diqi Lin, Zhongliang Xiao, Zichao Cai, Weiwen Huang, Xiaobing Tan, Lihua Chen}}
\author{Chao Li}
\author{Jia Chen}
\author{Xiaomin Zhang}
\authornote{Corresponding author. Email\enspace\href{mailto:zhangxiaomin@chinamobile.com}{zhangxiaomin@chinamobile.com}}
\author{Le Chen}
\author{Daiyuan Yu}
\author{Yihong Wu}
\author{Diqi Lin}
\author{Zhongliang Xiao}
\author{Zichao Cai}
\author{Weiwen Huang}
\author{Xiaobing Tan}
\author{Lihua Chen}
\newcommand{\sharedinstitution}{China Mobile Jiutian Artificial Intelligence Technology (Beijing) Co., Ltd.}
\affiliation{\institution{\sharedinstitution}\city{Beijing}\country{China}}
\renewcommand{\shortauthors}{Li et al.}
\makeatletter
\authorsaddresses{}
\providecommand{\@currentauthors}{}
\renewcommand{\@mkauthors}{%
  \global\setbox\mktitle@bx=\vbox{%
    \unvbox\mktitle@bx\par\medskip\centering
    {\large\sffamily
    Chao Li, Jia Chen, Xiaomin Zhang\textsuperscript{*}, Le Chen, Daiyuan Yu, Yihong Wu,\\
    Diqi Lin, Zhongliang Xiao, Zichao Cai, Weiwen Huang, Xiaobing Tan, Lihua Chen\par}
    \smallskip
    {\normalsize\sffamily \sharedinstitution, Beijing, China\par}
    \bigskip}}
\makeatother
\fi
\ifdefined\ASEreview\maketitle\fi
\begin{abstract}
A runbook can match a failing service by name and symptom yet describe a different system. A diagnostic agent searching a shared catalog can retrieve that procedure even when its query is accurate. Giving it the entire catalog instead consumes context at every turn. We study how these choices affect which procedures agents see, how much input they process, and which faults they diagnose.

We evaluate \TotalLiveEps{} episodes across three model families on \TotalCases{} incidents from one live Kubernetes application. We expand the catalog from 60 to 600 runbooks by adding synthetic peer systems. Our object-grounded retriever limits candidates to the incident workspace before matching entities, types, and symptoms.

With 240 runbooks, global hybrid search returned a procedure from another system in 36 of 40 Gemini episodes. Scoped object retrieval returned none. Compared with packing the full catalog, scoped retrieval reduced median cumulative input from 1,113,149 to 399,036 tokens. Both contrasts survived Holm correction. Neither primary localization contrast did. On 20 paired incidents with 600 runbooks, scoped retrieval cost \$0.92 versus \$2.86 for packing, but matched all faulty entities and mechanisms in only two cases versus four.

Retrieval quality also depended on how many results mattered. Replaying 94 Gemini queries, object ranking placed a gold entity first more often than scoped hybrid ranking but included it less often in the first four results. With DeepSeek, scoped retrieval localized \DSOffArmFEnt{} of incidents with thinking disabled and \DSOnArmFEnt{} with thinking enabled. Search timing differed between modes, although the traces cannot establish a causal effect. These findings separate the predictable benefits of restricting access from the less certain effects of runbook selection on diagnosis.
\end{abstract}
\ifdefined\ASEreview\else
\keywords{microservices, root cause analysis, runbooks, retrieval, software maintenance, LLM agents}
\maketitle
\fi

\section{Introduction}
\label{sec:intro}
Consider an alert about a growing message backlog. An engineer might consult a runbook for the affected queue, compare consumer lag with CPU utilization, and inspect the consumers that have fallen behind. A large language model (LLM) agent can perform these checks through tools. But the query might also match a guide for another team's queue. That guide may use the same service name and describe the same symptoms while directing the agent to a different set of metrics. Once the procedure appears in the conversation, it can shape which evidence the agent requests next.

Microservice diagnosis already requires linking observations across traces, logs, and metrics~\cite{dapper2010,otelSemconv}. Troubleshooting guides capture knowledge about how to interpret those observations~\cite{jiang2020tsg,rcacopilot}. Engineers can discard a guide for the wrong system before following any steps. An agent may consume search results as part of its next decision. An irrelevant procedure can therefore enter the investigation even if the final answer never cites it.

Three decisions arise when a platform serves several applications from one catalog. First, which procedures are eligible for a particular incident? Second, how should a search rank eligible procedures when the agent has a symptom but only a tentative component name? Third, should the platform provide procedures on a schedule or let the agent request them? Each choice can fail independently. Filtering can exclude a different system's procedure without improving the ranking of eligible ones. A relevant procedure can arrive after the agent has already identified the fault.

We study these decisions in microservice root cause analysis (RCA) with a shared telemetry interface and a catalog partitioned into workspaces. A workspace identifies the system under investigation. It remains fixed even when an agent revises its hypothesis about the faulty component. The server supplies the workspace, while the model supplies a tentative search query. We compare it with global hybrid retrieval, full-catalog prompting, and investigation without runbooks. The live comparisons evaluate complete delivery policies. A separate replay holds queries fixed and introduces a workspace-filtered hybrid baseline to distinguish filtering from ranking.

\finding{Contributions}
We first quantify how often global search returns procedures from other systems and how prompt usage changes when the catalog grows around a fixed target application. We then relate these measures to two diagnostic outcomes, identifying the complete set of faulty components and pairing each component with its failure mechanism. Finally, we examine when agents request procedures and trace cases in which the first search and final diagnosis point to different components. We report the primary tests separately from the exploratory comparisons across models and reasoning modes.

The distinction matters for deployment. On Gemini, the two on-demand policies consumed nearly the same median input despite a large difference in cross-system returns. In a separate comparison, providing every procedure consumed substantially more input but sometimes produced more complete diagnoses. A decision about the cost of delivery alone would miss both observations.

\section{Background and Related Work}
\label{sec:related}
\finding{Evidence access and diagnosis}
Microservice fault localization draws on dependencies and multiple telemetry sources~\cite{eadro2023}. Tool-using agents alternate between interpreting evidence and selecting the next observation~\cite{react2023,rcagent2024}. UModel organizes observations around operational objects~\cite{umodel2026}, GALA uses graph structure to guide investigations~\cite{gala2026}, and EviRCA separates evidence extraction from reasoning~\cite{evirca2026}. We use runtime identity to select procedures. The agent retains its telemetry tools even when the platform supplies no procedures.

\finding{Procedural knowledge}
Prior work recommends troubleshooting guides for service incidents~\cite{jiang2020tsg}, routes incidents to diagnostic handlers~\cite{rcacopilot}, and incorporates standard operating procedures into multi-agent investigations~\cite{flow2025}. Retrieval-augmented generation offers an alternative to supplying the entire collection~\cite{lewis2020rag}. A long context does not ensure that a model uses each item equally well~\cite{liu2024lost}. We vary the amount of unrelated material in a shared catalog while keeping the target procedures fixed. This design tests whether a procedure reaches the agent, how much input the agent processes, and whether it completes the diagnosis.

\finding{Evaluation of investigation policies}
OpenRCA, RCAEval, and SREGym offer complementary settings for studying diagnostic agents~\cite{openrca2025,rcaeval2025,sregym2026}. Comparisons of agent designs and tool interfaces show why the surrounding software matters when interpreting model performance~\cite{freetolook2026,luo2026}. Trajectory analysis can reveal differences hidden by final labels~\cite{diagguard2026}. In particular, an unsuccessful investigation can reflect a missed search, an irrelevant result, or a failure to interpret evidence after a relevant search. We record these stages separately where the logs permit.

\section{Runbook Delivery}
\label{sec:design}
\begin{figure*}[t]
\centering
\includegraphics[width=\textwidth]{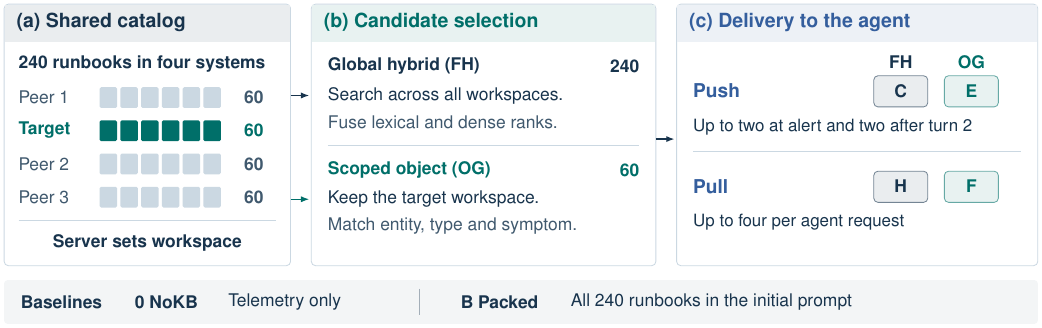}
\caption{The 240-runbook catalog and the six policies. Each block in (a) represents ten procedures. The server fixes the target workspace. Crossing the two rankers in (b) with the two schedules in (c) gives four retrieval policies. All six policies share the same telemetry tools.}
\Description{Global hybrid retrieval searches all four systems. Scoped object retrieval searches only the target system. Push schedules lookups and Pull lets the agent request them. NoKB and Packed bypass ranking.}
\label{fig:arch}
\end{figure*}
Figure~\ref{fig:arch} separates the source of a runbook from the point at which it enters the conversation. We use a short arm identifier throughout so that each comparison can be traced to its two policies.

\subsection{Scope and ranking}
Let $\mathcal R$ denote the catalog. Each procedure $r$ has a workspace label $w(r)$. For a session assigned to workspace $w$, the eligible set in isolated mode is
\[
 \mathcal R_w = \{r\in\mathcal R \mid w(r)=w\}.
\]
The server binds the session to $w$ when constructing the adapter. The search tool accepts an entity and a symptom, either of which may be omitted. It has no workspace argument. The adapter rejects attempts to override the scope. The shared public namespace is empty in this configuration.

For query $q=(e,s)$, the object-grounded (OG) adapter ranks candidates in $\mathcal R_w$ using canonical entity and alias matches, entity-type fallback, and lexical overlap with symptom descriptors. It returns up to four procedures per request. For example, a query about a cache can match a type-level procedure when the agent has yet to identify the affected cache instance. The adapter, \texttt{TrustedOGAdapter}, uses a workspace-scoped entity, type, and symptom index. It does not traverse dependency paths.

Filtering precedes ranking. A peer procedure therefore cannot occupy a result slot if the session and catalog labels are correct. This property says nothing about whether the agent supplies the correct $e$. A query about a healthy component can return four eligible procedures about that component.

The flat hybrid alternative (FH) searches $\mathcal R$. It fuses BM25 lexical ranks~\cite{robertson2009bm25} and dense ranks from a multilingual MiniLM encoder. Reciprocal rank fusion assigns each candidate the sum of $1/(60+j)$ over lists in which it appears at rank $j$. In the offline comparison we also restrict this same hybrid retriever to $\mathcal R_w$. This intermediate condition is important because changing from global FH to scoped OG changes both eligibility and ranking.

\subsection{When procedures enter the investigation}
\finding{Baselines}
Arm 0 (NoKB) provides telemetry alone. Arm B (Packed, called FatSkill in the logs) includes every procedure in the initial prompt. In catalogs with multiple systems, the target block is placed near the middle. This fixes one ordering and leaves sensitivity to position open.

\finding{Scheduled delivery}
Arms C (Push-FH) and E (Push-OG) supply up to two procedures based on the alert and up to two more after the second turn. The second request uses early telemetry observations. The OG path uses a deterministic suspect extractor to propose a component. A fixed schedule makes the initial search independent of the agent's willingness to request help.

\finding{On-demand delivery}
Arms H (Pull-FH) and F (Pull-OG) expose the same \texttt{search\_runbooks} tool and wording within a protocol. The model chooses its queries and can search repeatedly. In the guided protocol the instructions ask for a search after identifying a suspect and before returning a diagnosis. The runner still records an answer if the agent skips the search. Consequently, the limit of four procedures applies to a request, whereas Push allocates four slots across the episode.

\finding{Input accounting}
For a fixed alert and tool description, Pull places no catalog text in the initial prompt. With $R$ procedures of lengths $\ell_r$, packing adds $\sum_{r=1}^{R}\ell_r$ tokens up to formatting and tokenization effects. The initial Pull description stays constant as $R$ grows. Over an episode with $T$ model calls we measure cumulative input as $\sum_{t=1}^T I_t$, where $I_t$ is the reported input at call $t$. It includes repeated context and cached input. The fixed initial prompt imposes no bound on $T$, tool output, or the number of times the agent retrieves a procedure.

\section{Study Design}
\label{sec:method}
\subsection{Incidents and catalogs}
We use telemetry from one Kubernetes deployment of OpenTelemetry Demo~\cite{otelDemo}. Each task presents a business symptom and a time window. The agent can read traces and logs from OpenSearch, metrics from Prometheus, and a frozen Kubernetes inventory. A live episode is one model investigation using these tools against an incident window. Several episodes can investigate the same injection. Catalog expansion introduces no new running applications.

\finding{Incident selection}
The frozen manifest contains \TotalCases{} incidents. Ten retained single-root cases cover four entity--mechanism combinations labeled as novel in their original cohort, four cases with confusable symptoms, and two involving middleware. The remaining 30 cases are new injections. The manifest groups them into S1 (eight service faults involving network latency or CPU saturation), S2 (seven service faults including packet loss), S3 (seven dependency and entry-service faults), and S4 (eight concurrent two-root faults). The labels S1--S4 describe only the new injections.

A fault family identifies an entity and mechanism. The manifest records \KClusters{} distinct incident clusters. Its development-exposure flag marks \UnseenCases{} cases as belonging to families unseen during development. We use this flag throughout, independently of the original cohort labels. All eight compound incidents fall outside this subset. The unseen subset therefore differs from the full set in task difficulty as well as development exposure.

\finding{Catalog construction}
The target workspace contributes 60 runbooks at every size. Each synthetic peer contributes 60 more, with overlapping component names and symptom vocabulary. We evaluate catalogs with one, four, and ten systems (60, 240, and 600 procedures). A larger catalog adds plausible distractors for global search and more initial text for Packed. It leaves the eligible set for Pull-OG fixed. This experiment measures sensitivity to the growth of other workspaces. Growth within the target workspace is a different scaling question.

\subsection{Models, controls, and episode counts}
All arms have access to the same nine read-only observability tools and a separate Kubernetes snapshot reader. The tools support entry resolution, anomaly inspection, dependency and trace queries, and native storage queries. The harness limits individual tool responses, removes injection metadata from evidence, and requests a structured final diagnosis. For example, the agent can start with \texttt{entry\_resolve}, inspect an affected service with \texttt{diagnose\_service\_anomalies}, and follow a request with \texttt{trace\_tree}. It can also issue narrower queries through the storage interface. The agent chooses its own telemetry queries. Equal access therefore need not produce equal evidence histories.

The study includes \TotalLiveEps{} completed episodes, allocated as follows.
\begin{itemize}
\item \textbf{Gemini} (\texttt{gemini-3.5-flash-lite}). Six arms on 40 cases account for 240 episodes with 240 procedures. Packed and Pull-OG run on 20 of these cases at two additional catalog sizes, supplying 80 more. This gives \VFourTwoTwoEps{} episodes under the guided protocol.
\item \textbf{DeepSeek} (\texttt{DeepSeek-V4.1-Flash}). Arms 0, B, H, and F run on the same 40 incidents with thinking disabled and enabled, giving 160 episodes per mode. Neither mode includes Push.
\item \textbf{GLM} (\texttt{GLM-5.2}). Five arms on a 24-case subset supply 120 episodes with optional search. This comparison omits E.
\item \textbf{Prompt check}. An optional-search Gemini checkpoint contributes 60 episodes from six arms on ten incidents. Its guided counterparts already belong to the primary study.
\end{itemize}
The analysis pairs policies by incident within each comparison. It never treats the number of model calls, runs, or searches as the number of independent faults.

\finding{Protocol changes}
GLM used the original optional-search protocol. The Gemini checkpoint also left search optional. The checkpoint recorded a Pull-OG search in only one of ten episodes, below the protocol's adoption threshold. We retained that batch separately and added the same guided instruction to both Pull arms for the full Gemini and DeepSeek evaluations. All arms within a model share the turn budget, with up to 60 turns for Gemini and GLM and 45 for DeepSeek. We change DeepSeek's reasoning setting and observe when it searches. We did not assign agents to early and late search times.

\TableMainConfirmatory
\TablePrimaryHypotheses

\subsection{Outcomes and statistical analysis}
\finding{Diagnosis}
Let $G_i$ be the reference set of (entity, mechanism) pairs for incident $i$ and $P_i$ the predicted set after normalization. Let $\pi_e$ project a set of pairs onto its entities. We report
\begin{align}
 Y_i^{\rm ent} &= \mathbf{1}\{\pi_e(P_i)=\pi_e(G_i)\},\\
 Y_i^{\rm exact} &= \mathbf{1}\{P_i=G_i\}.
\end{align}
Entity exact match (Entity EM) gives no credit for missing or extra entities. Exact EM requires the mechanism to be attached to the correct entity. This distinction matters for S4, where finding one of two causes cannot satisfy either endpoint.

\finding{Returns and use}
An episode has a foreign return if any retrieved procedure belongs to a different workspace. We count such episodes among all assigned episodes, including those without a search. A separate flag records explicit foreign citations. Neither flag measures an agent's reliance on a procedure. We mark the return metric as inapplicable for NoKB and Packed. The latter includes peer procedures by design. For episodes with a search, we record the first search turn and its position as a fraction of the final turn count. We take the median of each quantity separately.

\finding{Efficiency}
We report first-call and cumulative prompt tokens, elapsed time, and recorded costs where available. A ratio of medians divides the two arm medians. Total cost adds charges across the stated cases. The two summaries can give different ratios. We compare costs within a provider and configuration because cache discounts, output charges, and pricing schedules differ.

\finding{Primary tests}
The four primary contrasts concern Gemini with 240 procedures. H1 and H2 compare Pull-OG localization with NoKB and Push-OG. H3 compares foreign returns under Pull-FH and Pull-OG. H4 compares cumulative input under Packed and Pull-OG. We use two-sided exact McNemar tests for H1--H3~\cite{mcnemar1947}, a paired Wilcoxon signed-rank test for H4~\cite{wilcoxon1945}, and Holm correction across these four tests at $\alpha=0.05$~\cite{holm1979}. We report small probabilities conservatively where the statistical export rounds them to zero.

For paired accuracy differences, the analysis resamples incident clusters with replacement, keeping both outcomes together, and uses 10,000 bootstrap draws for 95\% intervals~\cite{efron1994bootstrap}. For zero foreign returns we give a one-sided 95\% Clopper--Pearson upper bound~\cite{clopper1934}. Intervals describe individual comparisons. Exact EM, subset results, other models, timing, and replay are secondary or exploratory. Their nominal tests do not extend the primary family.

\section{Results}
\label{sec:results}
\begin{figure*}[t]
\centering
\includegraphics[width=\textwidth]{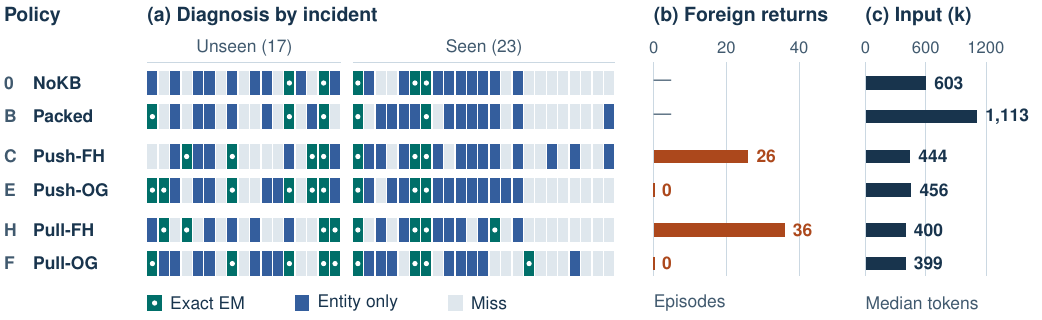}
\caption{Gemini with 240 runbooks. Each column in (a) tracks one incident across policies, grouped by whether its fault family appeared during development. Panel (b) counts episodes with a foreign return. Dashes indicate no search interface. Panel (c) reports median cumulative input in thousands of tokens.}
\Description{The two Pull policies have similar input volumes but differ by 36 foreign-return episodes. The incident matrix distinguishes exact diagnoses, correct entities with a mechanism error, and entity mismatches.}
\label{fig:n240}
\end{figure*}
\subsection{Which outcomes change under scoped retrieval?}
Table~\ref{tab:main-confirmatory} reports the six Gemini policies. Table~\ref{tab:primary-hypotheses} gives the four planned contrasts. Figure~\ref{fig:n240} shows why the choice of comparator matters. Comparing F with H tests the search policies, whereas comparing F with B also changes how much of the catalog the agent receives at the start.

\finding{Workspace scope (H3)}
Both Pull arms searched on all 40 incidents. Global hybrid retrieval returned at least one peer procedure in 36 episodes (\ArmHLeakPct{}). Scoped object retrieval returned none. The one-sided 95\% upper bound for F is \ArmFClopperUB{}. The scheduled policies showed the same direction, with 26 foreign returns in 40 episodes for C and none for E. The difference for Pull survived Holm correction. The empirical question here is how often global search crosses the boundary. Exclusion under correct labels follows directly from candidate filtering.

None of the Gemini episodes registered an explicit foreign citation. In particular, the 36 exposed Pull-FH investigations cannot be counted as 36 faulty diagnoses. Pull-FH localized 20 cases and Pull-OG localized 24. Nine disagreements favored Pull-OG and five favored Pull-FH ($p=0.42395$). The observed difference is compatible with a range of effects from $-7.5$ to $+27.5$ percentage points (pp) in the paired bootstrap interval.

\finding{Input and cost (H4)}
Packed used 65,956 median first-call tokens and Pull-OG used 5,076, a ratio of \HFourTurnOneRatio{}. Across complete investigations the medians were 1,113,149 and 399,036, respectively (\HFourTotalRatio{}). The cumulative contrast survived correction. Median episode costs were \$0.0819 and \$0.0385 (\HFourCostRatio{}). The corresponding totals over 40 cases were \$3.46 and \$1.73.

The comparison with Pull-FH puts these savings in perspective. Its median input was 400,267 tokens and its total cost was \$1.71. Thus an on-demand interface already captures much of the input advantage over packing. Restricting scope addresses a separate problem. NoKB also had a small initial prompt, yet its median cumulative input reached 603,244 tokens. It averaged 19.73 tool calls compared with 15.80 for Pull-OG. This difference illustrates why the initial prompt alone cannot predict episode cost.

\finding{Localization (H1 and H2)}
Pull-OG localized 24 cases (\ArmFEntPct{}), compared with 23 for NoKB (\ArmZeroEntPct{}) and 26 for Push-OG (\ArmEEntPct{}). The respective paired differences were $+2.5$ and $-5.0$ pp. Both adjusted $p$-values were 1.0. The intervals in Table~\ref{tab:primary-hypotheses} allow meaningful differences in either direction. The data do not establish equivalence.

Across the four retrieval arms, the mean Entity EM difference between the scoped object and global hybrid policies was $+7.50$ pp (95\% interval $[-6.25,21.25]$). The interaction, computed as $(F-H)-(E-C)$ in Entity EM, was $+5.0$ pp ($[-15.0,27.5]$). These contrasts jointly reflect scope and ranking. They provide little evidence that the preferred ranking policy depends on the delivery schedule.

\TableDeepSeekThinking

\finding{Mechanisms and incident mix}
Both OG policies matched all entity--mechanism pairs on nine cases (\ArmFEmPct{}). Packed and NoKB each matched five (\ArmBEmPct{}). For Pull-OG versus Packed, four discordant cases favored Pull-OG and none favored Packed. The bootstrap interval for the $+10.0$ pp difference was $[2.5,20.0]$ pp. The two-sided exact test gave $p=0.125$. With only four discordances, the empirical bootstrap cannot sample a loss that never occurred. We therefore treat the positive interval as descriptive.

On the \UnseenCases{} cases from unseen families, both OG policies localized 12, compared with nine for Packed and 11 for NoKB. On the seven S3 cases, however, Pull-OG localized two and Push-OG six. For S4, Push-FH identified both entities in three of eight incidents but never matched both mechanisms. Pull-OG identified both entities twice and both pairs once.

\begin{figure*}[t]
\centering
\includegraphics[width=\textwidth]{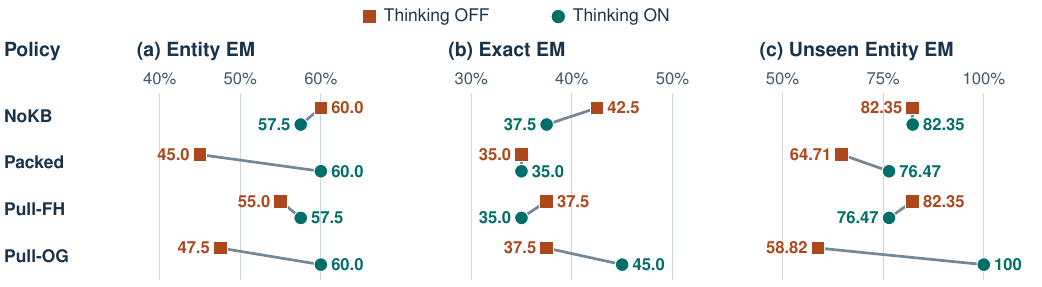}
\caption{DeepSeek with thinking disabled and enabled. Each line joins two results for the same policy. Panels (a) and (b) cover all 40 incidents. Panel (c) covers the 17 incidents from unseen families. Horizontal scales differ across panels.}
\Description{With thinking off and on, Pull-OG achieves 47.5 and 60 percent Entity EM overall and localizes ten and seventeen unseen cases, respectively.}
\label{fig:deepseek}
\end{figure*}
\finding{A compound failure}
In case \texttt{c30}, the reference pairs associate both the quote service and Kafka with packet loss. Packed reported those two components but assigned a service error to the quote service. Push-FH also found both components and assigned CPU saturation to the quote service. Pull-OG reported only the quote service. The first two predictions receive Entity EM credit. The third misses Kafka. All three fail Exact EM.

\subsection{Reasoning mode and search timing}
\label{sec:deepseek}

We ran the same four policies on DeepSeek with thinking disabled and enabled (Table~\ref{tab:deepseek-thinking}). The two modes present different accuracy trade-offs even though both exclude foreign procedures under Pull-OG.

\finding{Thinking OFF}
Pull-OG localized 19 of 40 cases (\DSOffArmFEnt{}), below NoKB (\DSOffArmZeroEnt{}) and Pull-FH (\DSOffArmHEnt{}), and one case above Packed (\DSOffArmBEnt{}). Against NoKB, Pull-OG gained two cases and lost seven ($-12.5$ pp, 95\% interval $[-27.5,2.5]$, $p=0.179688$). Pull-OG achieved \DSOffArmFEm{} Exact EM, tied with Pull-FH and below NoKB (42.5\%). It nevertheless had the lowest median input, total cost, and mean elapsed time among the four policies. A choice based only on those measures would have selected a policy that missed five more locations than telemetry alone.

\finding{Thinking ON}
Pull-OG and Packed each localized 24 cases. The tie hides four gains and four losses. Pull-OG matched all pairs on 18 cases (\DSOnArmFEm{}), compared with 14 for Packed (\DSOnArmBEm{}) and Pull-FH (\DSOnArmHEm{}) and 15 for NoKB (\DSOnArmZeroEm{}). Relative to Packed, the five gains and one loss give a $+10.0$ pp difference (95\% interval $[0.0,22.5]$, $p=0.21875$). The same point estimate appeared in Gemini. An exploratory summary of 80 model--incident pairs over the \emph{same 40 incidents} gives nine wins and one loss against Packed. We report these counts without treating the two model observations per incident as independent.

\finding{Subset composition}
Figure~\ref{fig:deepseek} shows the largest contrast in the unseen subset. With thinking enabled, Pull-OG localized all 17 cases and matched all pairs on 11. Packed localized 13 and matched all pairs on seven. Both comparisons with Packed had four wins and no losses ($p=0.125$ each). With thinking disabled, Pull-OG localized ten of the 17 cases and matched all pairs on eight. The subset contains no S4 incidents. On S4, Pull-OG failed to recover both entities in either mode, while Packed with thinking enabled recovered both in two cases. Performance on unseen families cannot stand in for performance on compound incidents.

\finding{Exposure and input}
With thinking disabled, Pull-FH returned foreign procedures in 32 of 40 episodes (\DSOffArmHLeak{}). With thinking enabled, it did so in 39 (\DSOnArmHLeak{}). Pull-OG returned none in either mode. The respective nominal paired tests gave $p<0.001$. Compared with Pull-OG, Packed used \DSOffTotalX{} as much median cumulative input with thinking disabled and \DSOnTotalX{} as much with thinking enabled. Packed used more input in 33 and 34 of the 40 paired episodes, respectively (both nominal $p<0.001$). With thinking enabled, Pull-FH used less median input than Pull-OG despite its high foreign-return rate.

\finding{Timing and paired changes}
Under Pull-OG, 37 episodes included a search with thinking disabled and 36 with thinking enabled. Among episodes with a search, the median first query occurred at turn \DSOffPullTurn{} with thinking disabled and \DSOnPullTurn{} with thinking enabled. The corresponding median fractions of elapsed turns were \DSOffPullPct{} and \DSOnPullPct{}. For comparison, Gemini first searched at median turn \ArmFMedPullTurn{} (\ArmFMedPullRatio{}). Relative timing depends on when the episode ends, which may itself depend on the search.

As an exploratory check, we restricted the comparison to the 34 incidents in which both modes searched. In 31 of these pairs the first search occurred at a later turn with thinking enabled. Of those 31, six changed from a localization miss to a hit, two changed from a hit to a miss, and 23 retained the same localization outcome. The shift in search timing was much more common than a change in correctness. This subset conditions on tool use, so we also report the full paired comparison.

Across all 40 Pull-OG pairs, enabling thinking coincided with nine gains and four losses in Entity EM ($p=0.2668$) and seven gains and four losses in Exact EM ($p=0.5488$). We also inspected eight cases selected because Pull-OG missed the entity with thinking disabled while Packed or Pull-FH found it. Six became entity hits with thinking enabled, four of them exact. This selection excludes losses in the opposite direction by design. The following traces illustrate why even a reversal need not implicate the first query.

\TableScaleCurve
\begin{figure*}[t]
\centering
\includegraphics[width=\textwidth]{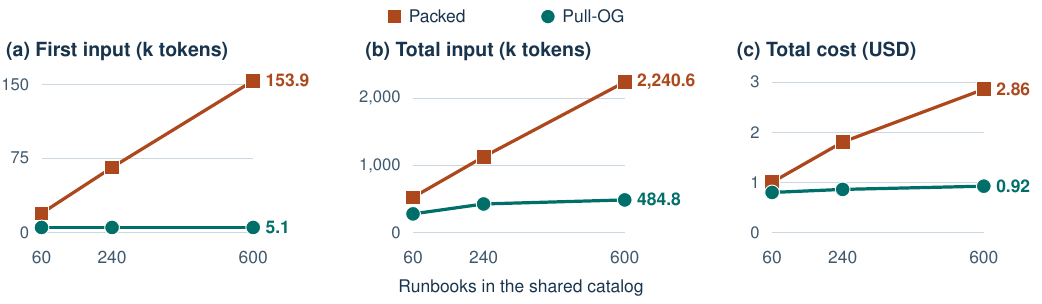}
\caption{Gemini on 20 paired incidents at three catalog sizes. Panels (a) and (b) show median input per episode. Panel (c) sums costs across the 20 episodes. The target workspace contains the same 60 procedures throughout.}
\Description{The initial input of Pull-OG stays at 5,076 tokens. Packed grows from 19,374 to 153,887. At 600 procedures Packed costs 2.86 dollars and Pull-OG costs 0.92 dollars.}
\label{fig:scale}
\end{figure*}
\finding{Case c19. A correct first suspect in both modes}
The reference diagnosis was Kafka CPU saturation. With thinking disabled, the agent first queried Kafka at turn 5 about a backlog and consumer lag. It then searched for \texttt{flagd} at turns 11 through 15 and reported a service error in \texttt{flagd}. With thinking enabled, it searched once, at turn 17, for Kafka. That query already mentioned CPU saturation. The final diagnosis matched the reference. Both runs began their searches with the correct component. The later query contained the correct mechanism before the runbook arrived.

Two other runs also ended with an incorrect \texttt{flagd} prediction with thinking disabled. In \texttt{b11}, both lookups named the correct product-reviews service. In \texttt{b08}, the agent issued no lookup at all. These traces support several explanations for a wrong final suspect, including a change of hypothesis during investigation. They cannot establish that an early runbook caused the error.

\subsection{Scaling the catalog around a fixed target}

Table~\ref{tab:scale-curve} and Figure~\ref{fig:scale} follow the same 20 incidents at each catalog size. The 240-procedure rows reuse those incidents from Table~\ref{tab:main-confirmatory}. All episodes completed, including those with the largest packed prompt.

The median first input for Pull-OG stayed at 5,076 tokens. For Packed it rose from 19,374 to 153,887, yielding a ratio of \ScaleSixTurnOneRatio{} at the largest size. The ratios of median cumulative input were $1.89\times$, $2.65\times$, and \ScaleSixTotalRatio{}, respectively (nominal paired $p=0.153646$, $0.000010$, and $0.000004$). The ratio at 240 differs from the full-cohort estimate because the cases differ. Pull-OG's median cumulative input varied despite its fixed initial prompt and eligible catalog.

At 600 procedures, Packed cost \$2.86 and Pull-OG cost \$0.92 over 20 episodes, a ratio of \ScaleSixCostRatio{} using unrounded charges. Pull-OG localized 13 cases and Packed localized 12. Yet Pull-OG matched both entities and mechanisms in two cases and Packed in four. At the two smaller sizes, Pull-OG recorded more exact matches. These observations support a cost comparison at the tested sizes. They establish neither an accuracy guarantee nor a universal catalog size at which to switch policies.

\begin{figure*}[t]
\centering
\includegraphics[width=\textwidth]{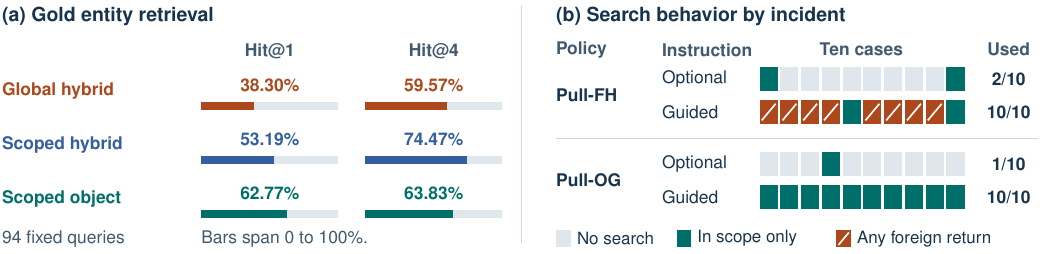}
\caption{Gemini retrieval and search behavior. (a) The same 94 queries are replayed under each ranking policy. (b) Each column tracks one checkpoint incident across instructions and policies. A foreign return means that at least one retrieved procedure belonged to a peer system.}
\Description{Scoped object ranking leads at rank one and scoped hybrid ranking leads at rank four. With guided instructions, both policies search all ten cases. Pull-FH returns foreign procedures in eight cases and Pull-OG in none.}
\label{fig:ablation}
\end{figure*}
\subsection{Optional retrieval on GLM}
\TableCrossModelGLM
The GLM evaluation provides a check under different instructions and on a smaller cohort (Table~\ref{tab:glm-crossmodel}). Pull-FH searched in 13 of 24 episodes and returned foreign procedures in nine. Pull-OG searched in nine and returned none. The latter zero includes 15 episodes with no search. Push-FH also returned peer procedures in nine episodes.

Packed used \GlmTurnOneRatio{} as many mean first-call tokens and \GlmTotalRatio{} as many mean cumulative tokens as Pull-OG. Pull-OG localized 11 cases and matched five exactly. Push-FH localized 13 and matched eight exactly. These observations extend the comparison of input volumes to a third model family. The optional protocol and different sample preclude a direct ranking of the models.

\section{Scope, Ranking, and Tool Use}
\label{sec:ablation}
\TableOfflineAblation

\subsection{What does object ranking add after filtering?}
For the 240-procedure Gemini comparison we replay 45 Pull-OG and 49 Pull-FH requests. Each of the 94 recorded queries is submitted to all three retrieval policies. The query, including any mistaken entity, remains fixed. We measure whether a gold entity occurs in the first result (Hit@1) or among the first four (Hit@4). Mean reciprocal rank (MRR) averages the inverse rank of the first match, assigning zero to misses. The foreign fraction here counts result slots, unlike the episode-level metric in H3.

Table~\ref{tab:offline-ablation} and Figure~\ref{fig:ablation}(a) show two different changes. First, limiting hybrid retrieval to the target workspace removed foreign results and raised Hit@1 from 38.30\% to 53.19\%. Second, replacing scoped hybrid ranking with scoped object ranking raised Hit@1 to 62.77\% but reduced Hit@4 from 74.47\% to 63.83\%. MRR was slightly higher for scoped hybrid ranking (0.6321 versus 0.6303).

For an interface displaying only the first procedure, the entity-match measure favors object ranking on these queries. A platform trying to include at least one relevant entity anywhere in a four-item list would favor scoped hybrid search. Entity labels alone cannot tell us whether the matching procedure distinguishes the correct mechanism. Nor can replay tell us what the agent would ask next if it saw a different list. Queries from one episode may be dependent, so we report descriptive query-level measures.

\subsection{What changes when search is requested explicitly?}
Figure~\ref{fig:ablation}(b) compares the optional and guided Gemini protocols on the ten checkpoint cases. Pull-OG adoption rose from one to ten episodes and Pull-FH adoption from two to ten. Under Pull-FH, the number of episodes with foreign returns rose from zero to eight. Under Pull-OG it remained zero.

The change in adoption did not translate directly into more correct diagnoses. Pull-OG localized six cases and matched two exactly under each protocol. Its recorded cost fell from \$0.76 to \$0.39. Even NoKB, which has no search tool, localized six cases in the first batch and seven in the second. The checkpoint triggered the protocol change, and the two batches were run at different times. This comparison documents a difference in tool use without isolating the effect of wording on accuracy or cost.

\section{Discussion}
\label{sec:discussion}
\finding{Set the boundary before optimizing relevance}
A diagnostic agent can reasonably change its mind about the failing service. It has little reason to change the system that owns the incident. The adapter makes the second decision once, outside the query. In the replay, even a hybrid retriever with this restriction returned no foreign procedures. The engineering case for enforcing scope therefore does not depend on adopting a particular ranker. A deployment should first verify the provenance of workspace assignments and catalog labels. Otherwise, the filter can consistently enforce the wrong boundary.

\finding{Choose a ranking objective that fits the interface}
A result card that exposes one procedure and a tool that sends a list to a model present different ranking problems. Our rank reversal between Hit@1 and Hit@4 suggests a concrete experiment. Hold scope fixed, reserve the first slot for an object match, and fill the remaining slots from scoped hybrid search after removing duplicates. Compare this policy with each constituent ranker on live diagnoses. The present data leave open whether the additional candidates help distinguish mechanisms or simply add distractions.

\finding{Measure what the agent knew before the search}
In \texttt{c19}, the later query already expressed the correct diagnosis. An evaluation that credits the returned procedure for the final answer would confuse evidence acquired before retrieval with information obtained from the result. A useful follow-up would record the leading candidate before search, randomize delivery at that point, and measure whether the next observation discriminates between competing causes. Such a trial could distinguish hypothesis generation from verification without using the eventual episode length to schedule an intervention.

\section{Threats to Validity}
\label{sec:threats}
\finding{Construct validity}
The gold pairs describe injected faults. Exact-set scoring penalizes both an incomplete list and a plausible additional diagnosis. It does not reward a correct propagation path, useful remediation, or a calibrated decision to abstain. A foreign-return flag records exposure, while a citation flag detects only explicit references. Neither captures all effects on the agent's investigation. The study does not test credential isolation or other access paths outside the runbook adapter.

\finding{Internal validity}
The shared tool set controls access to telemetry. It does not hold observations fixed after the first action. Agents choose their own evidence, can encounter truncated responses, and may repeat or skip a search. The online retrieval policies also differ in both scoping and ranking. The offline replay separates these changes for a fixed query but cannot supply the missing live comparison with scoped hybrid retrieval. A further baseline would pack only the target workspace, which could narrow the input difference relative to packing the entire shared catalog.

\finding{Statistical validity}
The main sample contains \TotalCases{} incident clusters in one application, with one observation per incident and policy in each main configuration. Reusing an incident across policies enables paired comparisons but does not measure run-to-run variance. Small numbers of discordant pairs limit precision even for seemingly large percentage differences. Only the four primary Gemini outcomes receive a multiplicity adjustment. Subset comparisons, case selection, and timing patterns warrant independent evaluation.

\finding{External validity}
Peer catalogs are synthetic. The study cannot estimate the frequency of vocabulary collisions in an arbitrary organization. A well-instrumented public application and rich read-only tools also make telemetry alone a competitive option. Other applications may offer different evidence or depend on local conventions. Provider charging, caching, and response latency are configuration-dependent. The GLM protocol differs from the guided runs, and the reasoning-mode comparison covers one model family.

\section{Conclusion}
\label{sec:conclusion}
Workspace filtering kept other systems' procedures out of the observed search results. On-demand access also reduced cumulative input relative to packing a growing shared catalog. The implications for diagnosis were less uniform. Scoped ranking improved first-position entity matches over scoped hybrid search while losing coverage across four slots. The two primary localization tests remained inconclusive. With thinking disabled, the least expensive DeepSeek policy localized fewer incidents than telemetry alone. These results support evaluating scope, input volume, and diagnostic correctness separately when deciding how an agent should receive operational knowledge.

\section*{Data Availability}
The study records include a frozen incident manifest, anonymized episode logs, and aggregate retrieval and statistical summaries. The application is publicly documented~\cite{otelDemo}. This version provides no public archive link for the study-specific records. Independent replay of the live investigations also requires the incident-window telemetry, catalog, and agent configuration.

\ifdefined\ASEreview
\IEEEtriggeratref{16}
\bibliographystyle{IEEEtran}
\else
\bibliographystyle{ACM-Reference-Format}
\fi
\bibliography{references}

@techreport{dapper2010,
  author      = {Sigelman, Benjamin H. and Barroso, Luiz Andr{\'e} and Burrows, Mike and Stephenson, Pat and Plakal, Manoj and Beaver, Donald and Jaspan, Saul and Shanbhag, Chandan},
  title       = {Dapper, a Large-Scale Distributed Systems Tracing Infrastructure},
  institution = {Google, Inc.},
  year        = {2010},
  url         = {https://research.google/pubs/dapper-a-large-scale-distributed-systems-tracing-infrastructure/}
}

@misc{otelSemconv,
  author = {{OpenTelemetry Authors}},
  title  = {{OpenTelemetry} Semantic Conventions},
  year   = {2026},
  note   = {Official specification},
  url    = {https://opentelemetry.io/docs/specs/semconv/}
}

@misc{otelDemo,
  author = {{OpenTelemetry Authors}},
  title  = {{OpenTelemetry Demo}: Documentation and Architecture},
  year   = {2026},
  note   = {Official project documentation},
  url    = {https://opentelemetry.io/docs/demo/}
}

@inproceedings{jiang2020tsg,
  author    = {Jiang, Jiajun and Lu, Weihai and Chen, Junjie and Lin, Qingwei and Zhao, Pu and Kang, Yu and Zhang, Hongyu and Xiong, Yingfei and Gao, Feng and Xu, Zhangwei and Dang, Yingnong and Zhang, Dongmei},
  title     = {How to Mitigate the Incident? An Effective Troubleshooting Guide Recommendation Technique for Online Service Systems},
  booktitle = {Proceedings of the 28th ACM Joint Meeting on European Software Engineering Conference and Symposium on the Foundations of Software Engineering (ESEC/FSE), Industry Track},
  year      = {2020},
  pages     = {1410--1420},
  doi       = {10.1145/3368089.3417054},
  publisher = {ACM}
}

@inproceedings{react2023,
  author    = {Yao, Shunyu and Zhao, Jeffrey and Yu, Dian and Du, Nan and Shafran, Izhak and Narasimhan, Karthik and Cao, Yuan},
  title     = {{ReAct}: Synergizing Reasoning and Acting in Language Models},
  booktitle = {The Eleventh International Conference on Learning Representations (ICLR)},
  year      = {2023},
  url       = {https://openreview.net/forum?id=WE_vluYUL-X}
}

@inproceedings{rcagent2024,
  author    = {Wang, Zefan and Liu, Zichuan and Zhang, Yingying and Zhong, Aoxiao and Wang, Jihong and Yin, Fengbin and Fan, Lunting and Wu, Lingfei and Wen, Qingsong},
  title     = {{RCAgent}: Cloud Root Cause Analysis by Autonomous Agents with Tool-Augmented Large Language Models},
  booktitle = {Proceedings of the 33rd ACM International Conference on Information and Knowledge Management (CIKM)},
  year      = {2024},
  pages     = {4966--4974},
  publisher = {ACM},
  url       = {https://arxiv.org/abs/2310.16340}
}

@misc{umodel2026,
  author        = {Pei, Changhua and Li, Zheyuan and Wang, Zexin and Cui, H. and Nie, X. and Zhou, Q. and Situ, F. and Zhang, C. and Zhang, X. and Wen, X. and Xie, G. and Li, J. and Pei, Dan},
  title         = {{UModel}: An Agent-Ready Observability Data Modeling Method at Scale},
  year          = {2026},
  eprint        = {2606.04799},
  archivePrefix = {arXiv},
  url           = {https://arxiv.org/abs/2606.04799}
}

@misc{flow2025,
  author        = {Pei, Changhua and Wang, Zexin and Liu, Fengrui and Li, Zeyan and Liu, Yang and He, Xiao and Kang, Rong and Zhang, Tieying and Chen, Jianjun and Li, Jianhui and Xie, Gaogang and Pei, Dan},
  title         = {{Flow-of-Action}: {SOP} Enhanced {LLM}-Based Multi-Agent System for Root Cause Analysis},
  year          = {2025},
  eprint        = {2502.08224},
  archivePrefix = {arXiv},
  url           = {https://arxiv.org/abs/2502.08224}
}

@misc{diagguard2026,
  author        = {Lu, Qisheng and Fang, Aoyang and Xu, Junjielong and Shang, J. and Zhang, S. and Yang, Y. and Yan, X. and He, Pinjia},
  title         = {Beyond Fault Localization: A Trajectory-Level Study of {LLM} Agents for Microservice Root Cause Analysis},
  year          = {2026},
  eprint        = {2608.21310},
  archivePrefix = {arXiv},
  url           = {https://arxiv.org/abs/2608.21310}
}

@misc{freetolook2026,
  author        = {Bi, Tingzhu and Zhang, Xun and Li, Jinglin and Wang, Ping and Ma, Meng},
  title         = {Free to Look, Free to Reason: Simple {LLM} Harnesses Outdiagnose Hand-Crafted Root Cause Analysis Agents},
  year          = {2026},
  eprint        = {2610.35767},
  archivePrefix = {arXiv},
  url           = {https://arxiv.org/abs/2610.35767}
}

@misc{luo2026,
  author        = {Luo, Y. and Gao, R. and Zhou, Z. and Liu, C. and You, Y. and Sun, Y. and Zhang, S. and Fu, Q. and Wang, S. and Pei, Dan},
  title         = {Rethinking Tool Design for Agentic {RCA}: A Controlled Empirical Study},
  year          = {2026},
  eprint        = {2610.05009},
  archivePrefix = {arXiv},
  url           = {https://arxiv.org/abs/2610.05009}
}

@misc{gala2026,
  author        = {Tian, Y. and Liu, Y. and Chong, Z. and Huang, Z. and Li, Y. and Jacobsen, Hans-Arno},
  title         = {{GALA}: Graph-Augmented {LLM} Agents for Root Cause Analysis and Incident Response in Microservices},
  year          = {2026},
  eprint        = {2608.08968},
  archivePrefix = {arXiv},
  url           = {https://arxiv.org/abs/2608.08968}
}

@misc{evirca2026,
  author        = {Wang, Y. and Qin, Z. and Wang, X. and Li, G. and Li, W. and Deng, S.},
  title         = {{EviRCA}: Decoupling Evidence Extraction from Reasoning for Microservice Root-Cause Analysis},
  year          = {2026},
  eprint        = {2609.19825},
  archivePrefix = {arXiv},
  url           = {https://arxiv.org/abs/2609.19825}
}

@misc{rcacopilot,
  author        = {Chen, Yinfang and Xie, Huaibing and Ma, Minghua and Kang, Yu and Gao, Xin and Shi, Liu and Cao, Yunjie and Gao, Xuedong and Fan, Hao and Wen, Ming and Zeng, Jun and Ghosh, Supriyo and Zhang, Xuchao and Zhang, Chaoyun and Lin, Qingwei and Rajmohan, Saravan and Zhang, Dongmei and Xu, Tianyin},
  title         = {Automatic Root Cause Analysis via Large Language Models for Cloud Incidents},
  year          = {2024},
  eprint        = {2305.15778},
  archivePrefix = {arXiv},
  url           = {https://arxiv.org/abs/2305.15778}
}

@inproceedings{eadro2023,
  author    = {Lee, Cheryl and Yang, Tianyi and Chen, Zhuangbin and Su, Yuxin and Lyu, Michael R.},
  title     = {{Eadro}: An End-to-End Troubleshooting Framework for Microservices on Multi-Source Data},
  booktitle = {Proceedings of the 45th IEEE/ACM International Conference on Software Engineering (ICSE)},
  year      = {2023},
  pages     = {1750--1762},
  publisher = {IEEE}
}

@inproceedings{openrca2025,
  author    = {Xu, Junjielong and Zhang, Qinan and Zhong, Zhiqing and He, Shilin and Zhang, Chaoyun and Lin, Qingwei and Pei, Dan and He, Pinjia and Zhang, Dongmei and Zhang, Qi},
  title     = {{OpenRCA}: Can Large Language Models Locate the Root Cause of Software Failures?},
  booktitle = {The Thirteenth International Conference on Learning Representations (ICLR)},
  year      = {2025},
  url       = {https://openreview.net/forum?id=M4qNIzQYpd}
}

@inproceedings{rcaeval2025,
  author    = {Pham, Luan and Zhang, Hongyu and Ha, Huong and Salim, Flora and Zhang, Xiuzhen},
  title     = {{RCAEval}: A Benchmark for Root Cause Analysis of Microservice Systems with Telemetry Data},
  booktitle = {Companion Proceedings of the ACM on Web Conference 2025},
  year      = {2025},
  pages     = {777--780},
  doi       = {10.1145/3701716.3715290},
  publisher = {ACM}
}

@misc{sregym2026,
  author        = {Clark, J. and Su, Y. and Pial, S. M. R. and Tian, Y. and Gniedziejko, L. and Jacobsen, Hans-Arno and Chen, Y. and Xu, Tianyin},
  title         = {{SREGym}: A Live Benchmark for {AI} {SRE} Agents with High-Fidelity Failure Scenarios},
  year          = {2026},
  eprint        = {2605.07161},
  archivePrefix = {arXiv},
  url           = {https://arxiv.org/abs/2605.07161}
}

@inproceedings{lewis2020rag,
  author    = {Lewis, Patrick and Perez, Ethan and Piktus, Aleksandra and Petroni, Fabio and Karpukhin, Vladimir and Goyal, Naman and K{\"u}ttler, Heinrich and Lewis, Mike and Yih, Wen-tau and Rockt{\"a}schel, Tim and Riedel, Sebastian and Kiela, Douwe},
  title     = {Retrieval-Augmented Generation for Knowledge-Intensive {NLP} Tasks},
  booktitle = {Advances in Neural Information Processing Systems (NeurIPS)},
  volume    = {33},
  pages     = {9459--9474},
  year      = {2020}
}

@article{robertson2009bm25,
  author  = {Robertson, Stephen and Zaragoza, Hugo},
  title   = {The Probabilistic Relevance Framework: {BM25} and Beyond},
  journal = {Foundations and Trends in Information Retrieval},
  volume  = {3},
  number  = {4},
  pages   = {333--389},
  year    = {2009}
}

@article{liu2024lost,
  author  = {Liu, Nelson F. and Lin, Kevin and Hewitt, John and Paranjape, Ashwin and Bevilacqua, Michele and Petroni, Fabio and Liang, Percy},
  title   = {Lost in the Middle: How Language Models Use Long Contexts},
  journal = {Transactions of the Association for Computational Linguistics (TACL)},
  volume  = {12},
  pages   = {157--173},
  year    = {2024}
}

@article{mcnemar1947,
  author  = {McNemar, Quinn},
  title   = {Note on the Sampling Error of the Difference Between Correlated Proportions or Percentages},
  journal = {Psychometrika},
  volume  = {12},
  number  = {2},
  pages   = {153--157},
  year    = {1947}
}

@article{holm1979,
  author  = {Holm, Sture},
  title   = {A Simple Sequentially Rejective Multiple Test Procedure},
  journal = {Scandinavian Journal of Statistics},
  volume  = {6},
  number  = {2},
  pages   = {65--70},
  year    = {1979}
}

@article{wilcoxon1945,
  author  = {Wilcoxon, Frank},
  title   = {Individual Comparisons by Ranking Methods},
  journal = {Biometrics Bulletin},
  volume  = {1},
  number  = {6},
  pages   = {80--83},
  year    = {1945}
}

@article{clopper1934,
  author  = {Clopper, C. J. and Pearson, Egon S.},
  title   = {The Use of Confidence or Fiducial Limits Illustrated in the Case of the Binomial},
  journal = {Biometrika},
  volume  = {26},
  number  = {4},
  pages   = {404--413},
  year    = {1934}
}

@book{efron1994bootstrap,
  author    = {Efron, Bradley and Tibshirani, Robert J.},
  title     = {An Introduction to the Bootstrap},
  publisher = {Chapman and Hall/CRC},
  year      = {1994}
}
\end{document}